\RequirePackage{etex}
\documentclass{pas}

\RequirePackage{fix-cm}

\usepackage{multirow}

\begin{document}

\lefttitle{Publications of the Astronomical Society of Australia}
\righttitle{Rasha et al.}

\jnlPage{1}{4}
\jnlDoiYr{2021}
\doival{10.1017/pasa.xxxx.xx}

\articletitt{Research Paper}

\title{Conversion of a Telecommunications Antenna into a Radio Telescope: Laser-Scanning Metrology of the Complete Cassegrain Beam-Waveguide System}

\author{\sn{Asif} \gn{Rasha}$^{1}$,\sn{Tim} \gn{Natusch}$^{1}$, \sn{Robin} \gn{Mcneill}$^{2}$ and \sn{Sergei} \gn{Gulyaev}$^{1}$ }

\affil{$^1$Auckland University of Technology, Engineering, Computer and Mathematical Sciences, Auckland, New Zealand and $^2$Space Operations New Zealand, Hargest House, 62 Deveron Street, Invercargill, New Zealand}

\corresp{Asif Rasha, Email: arasha@aut.ac.nz}


\history{(Received xx xx xxxx; revised xx xx xxxx; accepted xx xx xxxx)}

\begin{abstract}
Redundant telecommunications antennas are increasingly being converted into radio telescopes, but the surface accuracy and optical alignment of their reflectors are often unverified after decades of operation. Efficiency estimates for radio telescopes are commonly based on the surface accuracy of the main reflector (MR) alone. The sub-reflector (SR) is sometimes included, but the beam-waveguide (BWG) mirrors are rarely assessed. We report a laser-scanning (LS) characterisation of all six reflecting surfaces of the Warkworth 30-m BWG Cassegrain antenna, whose conversion into a radio telescope was described in this journal by Woodburn et al. (2015). Earlier metrology of this antenna covered the MR and SR only; here the measurements are extended to the four BWG mirrors. To our knowledge, this is the first LS study to measure the MR, SR and BWG mirrors of a Cassegrain antenna together in a single registered frame, defined at the MR vertex. Each surface was segmented and fitted to a reference model: a shaped paraboloid (MR), a shaped hyperboloid (SR), planes (flat BWG mirrors) and off-axis paraboloids (curved BWG mirrors). The surface root mean square (RMS) residuals range from 0.7 to 1.5 mm. Measured diameters and mirror separations agree with the manufacturer schematic to within a few per cent. Ray tracing of the reconstructed optics gives the focal points of the optical system, including the focus at the feed position, and serves as a consistency check on the measured geometry. Using the Ruze equation, the MR surface RMS corresponds to an indicative surface-error efficiency of about 88\% at 6 GHz. Combining all six surfaces in quadrature gives an overall RMS of about 2.3 mm and an indicative surface-error efficiency of about 71.9\%, so omitting the SR and BWG mirrors from the error budget could overestimate efficiency. The results provide an as-built description of the Warkworth reflecting system, including the surface RMS residuals, relative mirror positions and feed-position focus. This information can support receiver placement, future
band upgrades and geodetic modelling for Warkworth, while the same approach can be applied to other converted Cassegrain antennas.
\end{abstract}


\maketitle

\section{Introduction}\label{sect:intro}

In recent years, the Square Kilometre Array (SKA) \citep{SKA} has been under construction in Australia and South Africa.  Its mid-frequency component, SKA-Mid, is planned to comprise 197 dishes in South Africa, operating from 350~MHz to 15.4~GHz. This total includes the 64 13.5-m dishes of its precursor MeerKAT \citep{meerkat2026}, which is already operational. The Australian SKA Pathfinder (ASKAP), a precursor array of 36 12-m dishes in Western Australia, has contributed to discoveries including fast radio bursts \citep{ASKAP_FRB} and long-period radio transients \citep{caleb2024emission}. Surface accuracy affects the data quality these arrays can achieve, so their reflectors are monitored and, where possible, corrected, for example by panel adjustment of the main reflector (MR) \citep{photogrammetricASKAP}.

The same concern applies to a different class of facility. Several redundant telecommunications antennas of 20--32~m have been converted, or considered for conversion, into radio telescopes, including systems in Ghana \citep{proven2026ghana}, Greece \citep{gizani2022greece}, Peru \citep{hoare2012recycling} and New Zealand \citep{woodburn2015conversion}. With suitable receivers and back-ends, these antennas can support astronomical observations and, in some cases, spacecraft communications. For example, the Warkworth 30-m antenna has been proposed for Deep Space Network and lunar applications at S- and X-band \citep{Christophe2025}, while Goonhilly in the UK has supported lunar spacecraft operations \citep{ehlmann2026lunar}. SKA South Africa has led efforts to convert unused telecommunications dishes in partner countries, including Botswana, Ghana, Kenya, Madagascar, Mauritius, Mozambique, Namibia and Zambia, into radio telescopes for the African VLBI Network (AVN), with Ghana's former telecommunication dish already successfully converted \citep{atemkeng2022radio,proven2026ghana}. After decades of service as telecommunications antennas, their surface quality
and optical alignment may have changed, and the original design information may be incomplete, proprietary, or no longer representative of their present condition.

Accurate knowledge of antenna surfaces and optics is also important for geodetic very long baseline interferometry (VLBI). In VLBI, telescopes observe simultaneously, and differences in signal arrival times are used to determine the baselines between their reference points. The delay model must account for the path from each telescope's reference point to its feed, and this path changes as the structure deforms. Elevation-dependent deformation of the MR has been modelled as a change in focal length \cite{holst2012estimation}, but the focus at the feed also depends on the sub-reflector and the beam-waveguide mirrors. For a converted Cassegrain antenna, however, the focus at the feed, which the delay model depends on, may not be documented for the complete optical path.

The Warkworth 30-m antenna near Auckland, New Zealand presents a representative case study. It was commissioned in 1984 for satellite telecommunications and was later converted into a radio telescope. Its conversion was described in this journal by \citet{woodburn2015conversion}, and metrology of its main reflector (MR) and sub-reflector (SR) was later reported by \citet{rasha2019conversion}. The present paper continues that work by extending the measurements to the beam-waveguide (BWG) mirrors, which route the signal from the SR to the receiver position in the pedestal room. Planned developments, including additional frequency bands and multi-feed, transmit-capable configurations, require the as-built condition of these mirrors and the resulting focus of the Cassegrain system to be known.

A Cassegrain BWG antenna has a parabolic MR, a hyperbolic SR, and a
sequence of flat and curved mirrors that deliver the signal to a receiver
room or pedestal-mounted instrumentation \citep{mizusawa1973beam}. The MR is the largest component and is subject to gravity-induced deformation as the
antenna changes elevation \citep{fu2022gravitational}, as well as deformation from wind \citep{hashimoto2020wind} and thermal loading. These effects move the surface away from its ideal shape and
reduce efficiency. For random surface errors the loss is commonly
described by the Ruze equation \citep{white1961focal}:

\begin{equation}
    \eta = \eta_0 \exp\left[-\left(\frac{4\pi\sigma}{\lambda}\right)^2\right],
    \label{eq:ruze}
\end{equation}

\noindent where $\eta$ is the resulting efficiency, $\eta_0$ is the ideal
efficiency without surface-error losses, $\sigma$ is the RMS surface error
and $\lambda$ is the observing wavelength. The equation isolates the
surface-error term. Illumination taper, spillover, blockage and feed
misalignment also reduce the overall aperture efficiency, and are not
included in the estimates presented here. The importance of surface
accuracy grows with frequency. At 8~GHz ($\lambda\approx37.5$~mm), for
example, an RMS error of 2.5~mm reduces the surface-error term to about
50\% of its ideal value.

Although the MR usually dominates the surface-error budget, a BWG antenna
is a multi-surface optical system. Errors in the SR and BWG mirrors, and
misalignment between surfaces, can cause focus errors, beam distortion and efficiency loss. A complete assessment of a converted antenna should
therefore include the SR and the BWG optics as well as the MR.

Established techniques for measuring large antennas include microwave
holography \citep{hunter2011holographic}, photogrammetry
\citep{losler2025innovative} and terrestrial laser scanning
\citep{salas2022evaluating}. Holography relates directly to RF
performance, but it requires specialised observing set-ups, suitable
reference sources and substantial effort, and it may represent the
combined response of several surfaces rather than each surface
separately. Photogrammetry can measure individual surfaces, but it
typically requires targets on the optics and good visibility, which is
difficult for BWG mirrors in confined, poorly lit enclosures. Terrestrial
laser scanning (LS) is a practical, non-contact alternative. It produces
dense point clouds of accessible surfaces without targets on the optics,
and has been applied to antennas from about 9~m \citep{belton2012modelling} to 100~m \citep{holst2012estimation} in diameter, including measurements of MRs and SRs at different elevations. To the best of our knowledge, however, LS has not previously been used to measure all reflecting surfaces of a Cassegrain BWG antenna, including the MR, SR and each BWG mirror, in a single registered reference frame.

Nominal manufacturer schematics are not a sufficient basis for the
upgrades described above. The drawings may not define the required
optical reference points, and the present surfaces and alignment may
differ from the original design because of installation tolerances,
maintenance history or long-term structural change. Without an as-built
assessment of the complete reflecting system, decisions on receiver
placement, feed alignment or structural modification rest on assumptions
that cannot be verified, which can increase technical and financial risk.

This paper reports an LS assessment of the complete reflecting system of
the Warkworth 30-m Cassegrain BWG antenna. A FARO S70 scanner was used to
measure the MR, SR and four BWG mirrors, which were registered in a common
frame defined at the MR vertex. The aims are:

\begin{enumerate}
    \item to measure the surface quality and geometric parameters of each reflecting surface;
    \item to determine the relative positions and orientations of the surfaces in the MR-vertex frame and compare them with the manufacturer schematic;
    \item to use the reconstructed surfaces in a ray-tracing model to locate the focal points of the optical system and to estimate the surface-error efficiency across Warkworth's relevant observing bands; and
    \item to provide CAD-compatible reconstructed surfaces for receiver installation, structural modification, electromagnetic modelling and maintenance.
\end{enumerate}

The results provide surface RMS residuals and relative positions for all six reflecting surfaces, together with ray-traced focal points along the optical train, to inform future upgrades. Although they come from one antenna, the approach can be applied to other converted Cassegrain BWG antennas whose mirrors can be scanned.

\section{Methodology}

\subsection{Warkworth 30 m  Ground Station}

The Warkworth 30~m is a Cassegrain wheel-on-track BWG antenna.
It was commissioned in 1984 by NEC Corporation, Japan, as a satellite
antenna for telecommunication between New Zealand and the Pacific Islands
via geosynchronous satellite. Telecom New Zealand owned and operated it until it
was no longer required for its original telecommunication function. It was
later acquired by the AUT Institute for Radio Astronomy and Space Research
and converted into a radio telescope \citep{woodburn2015conversion}. The initial conversion process began in 2012, with the first astronomical observation conducted in June 2014. Significant work was undertaken during the conversion, including
the replacement of the control systems, cable-wrap system, motors, and
receiver systems. Space Operations New Zealand acquired the Warkworth facility in 2023 and upgraded the 30~m antenna for deep-space tracking, including the installation of a new S-band receiver and transmitter system \citep{Christophe2025}. Planned future upgrades include the installation of a rotating mirror in the pedestal room to steer the beam beyond the current feed-horn focus, a configuration similar to that used in NASA's Deep Space Network 34~m BWG antennas. A complete geometric and optical characterization of the Cassegrain system, as presented in this work, therefore provides an essential reference for planning these future upgrades.

\begin{figure}[htbp]
\centerline{\includegraphics[width=0.48\textwidth]{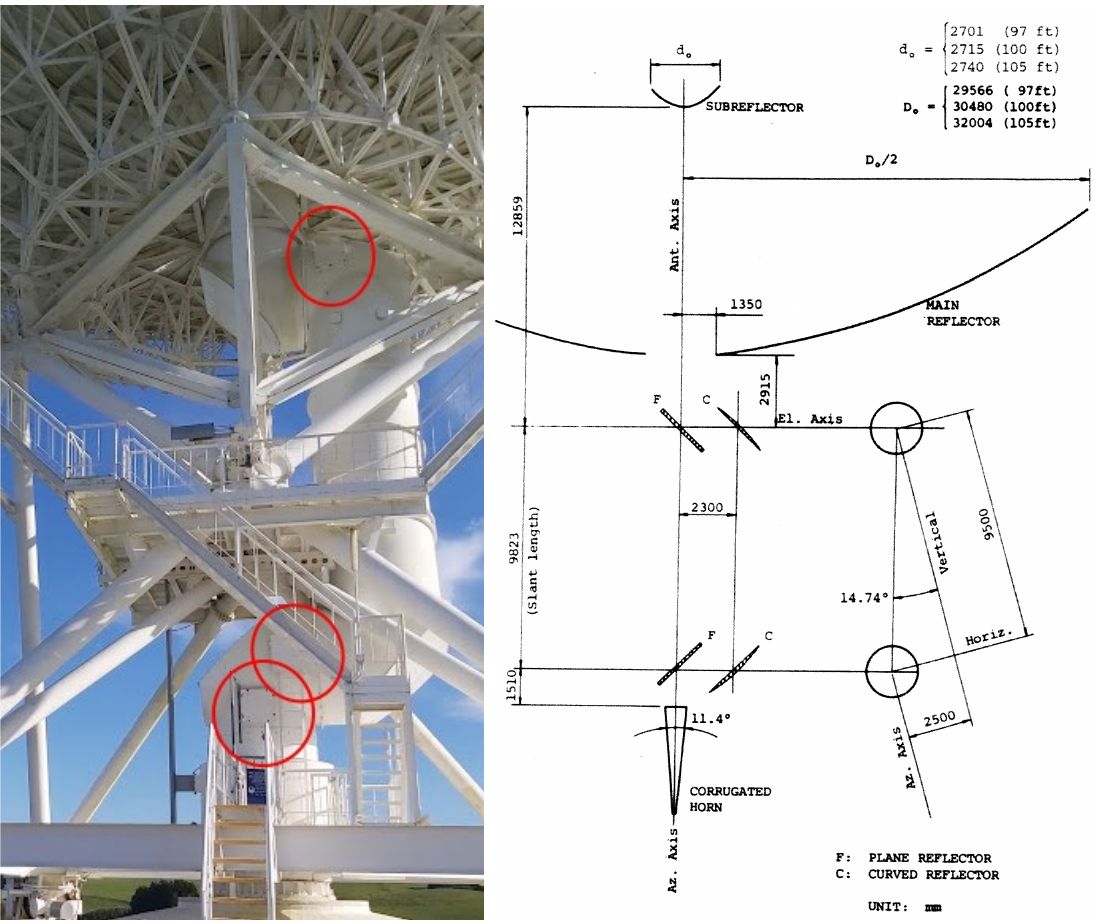}}
\caption{Top: The Warkworth 30 m with access hatch to the BWG systems circled in red. The bottom hatch access was used to scan the bottom BWG mirrors, including BWG2. Bottom: A schematic of the Cassegrain antenna geometry from NEC Corporation.}
\label{Figure 1}
\end{figure}

\subsection{Faro Laser Scanner}

A FARO S70 terrestrial laser scanner (LS) was used to scan the Cassegrain system. The LS uses LIDAR technology to do a complete $4\pi$ steradian scan of the surroundings. It has a range of $0.6$ to $70~m$, although point accuracy decreases with increasing distance, along with measured point density. The LS has a 3D point accuracy of $\pm2~mm$ at a distance of 10 m \citep{FaroPerformanceSpec} , and each scan generated millions of point clouds within around 10 minutes per scan. The LS is portable and weighs around $5~kg$ and can operate at temperatures ranging from \(-20^{\circ}C\) to \(55^{\circ}C\). The scanning took place in early April 2025, with the whole process taking eight hours to complete. The maximum day-time temperature was $19^\circ$ celcius, this was not expected to have a significant contribution to thermal deformation of the MR.

FARO Spherical targets \citep{FARO2026} and checkerboards were used for combining scans taken from different positions. Faro spheres have a white diffuse reflective surface that are used to register and combine multiple scans with the target being present as the common object in all scans. The sphere has a radius of $72~mm$ and is automatically detected by the FARO Scene Software \citep{FaroSceneManual} that was used for data processing. Faro checkerboard targets were used inside the BWG opening for locations where mounting the target spheres was not possible. Like spheres, these checkerboard stickers are automatically detected by FARO Scene. 

\subsection{LS Scanning process}

The acquisition sequence proceeded from the MR and SR, followed by the four beam-waveguide (BWG) mirrors. The LS was repositioned as necessary to obtain line-of-sight coverage of the reflector surfaces and to provide common registration references between adjacent scans.

\begin{figure}
\centerline{\includegraphics[width=0.48\textwidth]{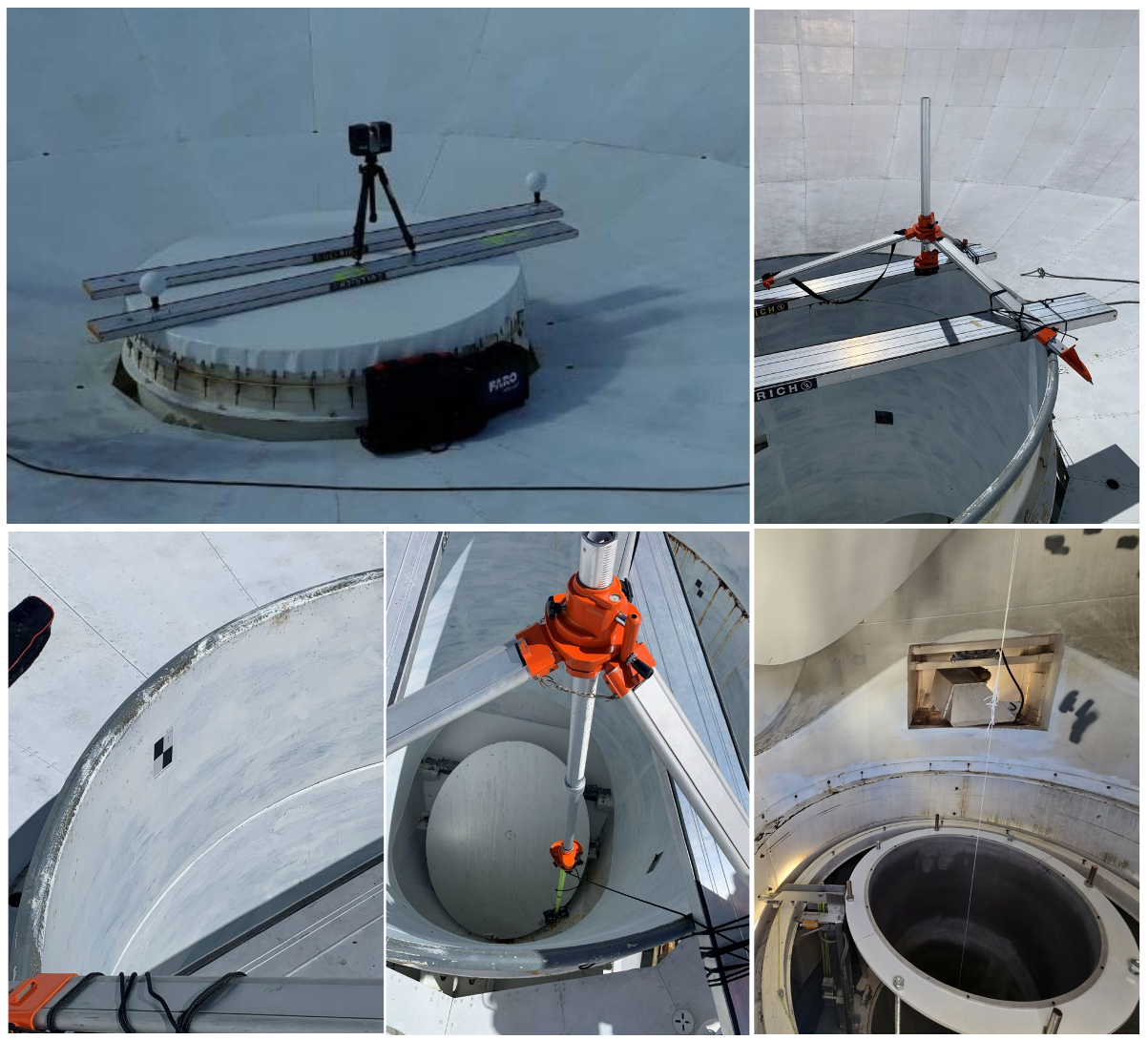}}
\caption{Top Left: The LS positioned on top of the BWG mirror for an initial test scan of the MR and the SR. Top Right: The mount used after removing the BWG cover. The LS scanned the MR, SR and the opening of the BWG tube, which also captured the checkerboard targets. Bottom Left: A checkerboard target positioned near the BWG opening. Bottom middle: The inverted mount used to lower the LS that scanned BWG1 and BWG2 simultaneously. Bottom right: An image from the bottom hatch showing the feed horn opening, and part of the BWG4 on the top left. The LS was placed on the top right in the image that scanned simultaneously scanned BWG2, 3 and 4.}
\label{Figure 2}
\end{figure}

For the initial scan, two wooden planks were positioned across the BWG opening to support the LS, as shown in Figure \ref{Figure 2}. The MR cover was removed, checkerboard targets were placed inside the BWG tube below the central opening, and spherical targets were distributed across the MR. From this position, the LS captured the MR, SR, the MR-mounted spherical targets, and the checkerboard targets within the BWG tube.

The LS was subsequently mounted upside down and lowered beside the upper flat BWG mirror (BWG1) (see Figure \ref{Figure 2}). This scan captured BWG1, the adjacent upper curved mirror (BWG2), and the checkerboard targets in the BWG tube. Additional scans were acquired during repositioning to retain common targets with the MR and SR scans. Finally, the lower curved mirror (BWG3) and lower flat mirror (BWG4) were scanned through the lower access hatch. This scan also
included BWG2, which provided a common surface for registering the lower BWG scanned surfaces to the scan containing BWG1, the MR, and the SR.

\subsection{Data Processing}

The individual scans were registered in FARO SCENE \citep{FaroSceneManual} to form a common coordinate frame for the Cassegrain system. The initial scan, containing the MR, SR, and the BWG-tube opening, was registered with the subsequent BWG1 scan using the shared checkerboard targets. The upper scan of BWG1 also included BWG2 as both were scanned simultaneously. This was therefore used to register BWG2 with the combined MR--SR--BWG1 point cloud.

\begin{figure}
\centerline{\includegraphics[width=0.48\textwidth]{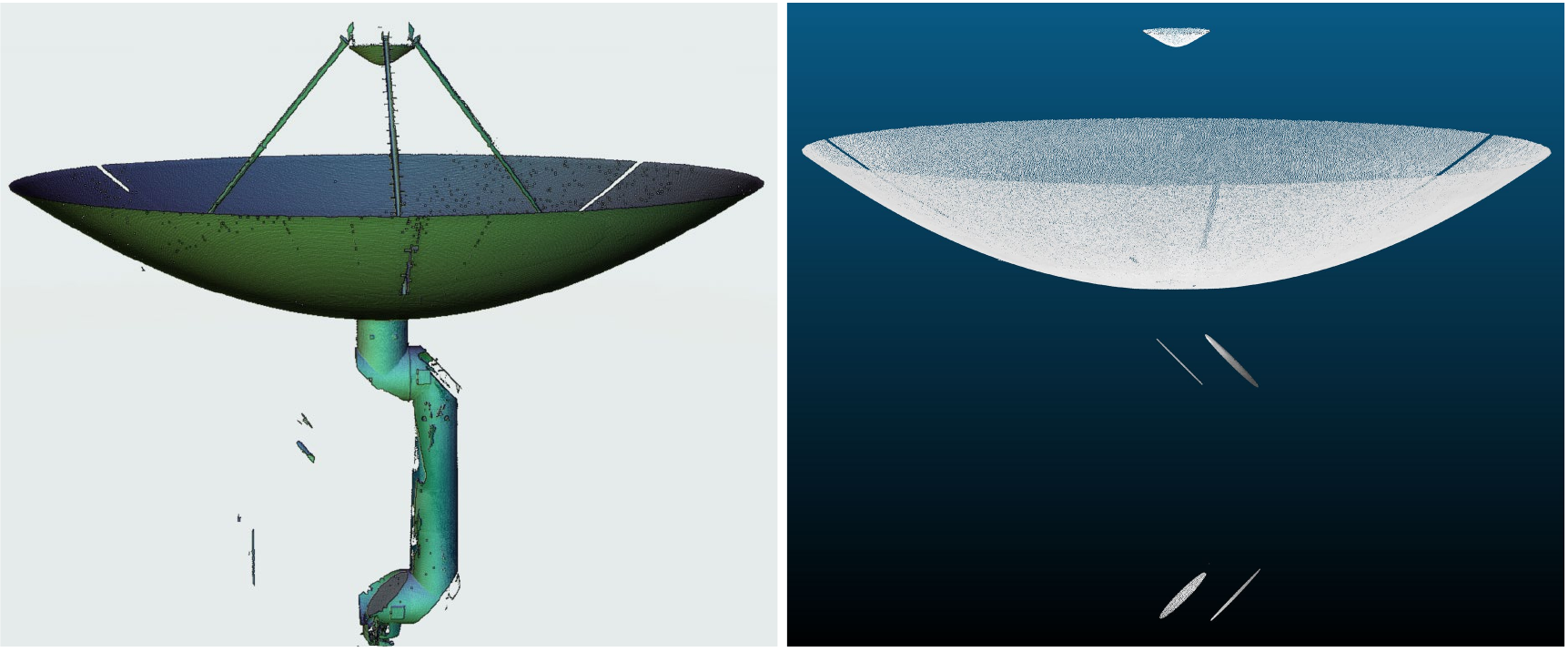}}
\caption{Left:A complete registered Cassegrain system after combining all the surfaces. Right: The MR, SR and the four BWG mirrors after removing the sub-structures including the SR legs and the BWG tube.}
\label{Figure 3}
\end{figure}

The lower scan, acquired through the bottom hatch, with the LS positioned next to BWG3 contained BWG2, BWG3 and BWG4. BWG2 was consequently used as the common reference surface to register the lower scan with the previously combined MR--SR--BWG1--BWG2 point cloud. This procedure produced a complete registered point cloud containing the MR, SR, and all four BWG mirrors (Figure \ref{Figure 3}).

The registered point cloud was subsequently processed in CloudCompare \citep{cloudcompare}. Unwanted structures, including the SR support legs, the BWG tube, and other non-reflector points, were removed to isolate the six surfaces of interest (Figure \ref{Figure 3}). The segmented point clouds were then spatially subsampled using a minimum-distance filter \citep{ebeida2012simple}. This step reduced the non-uniform point density caused by the radial scanning geometry, in which surfaces closer to the LS receive denser sampling than more distant surfaces. The minimum-distance filter retained only points separated by the specified threshold.

Following segmentation and subsampling, each BWG mirror and SR contained approximately $4{,}000$ points each, and the MR approximately $200{,}000$ points. Tests with progressively reduced point densities showed negligible changes in the estimated RMS values, indicating that the sampling density was sufficient for all optical elements. The resulting point clouds were used for the subsequent registration, surface fitting, centroid estimation, and orientation analyses.

\subsection{Coordinate Transformation and Surface Fitting}
\label{subsection:Coordinate Transformation}

The main reflector (MR) was selected as the primary geometric surface for establishing a common coordinate system for the scanned Cassegrain antenna. This choice follows the convention adopted in the NEC schematic (Figure \ref{Figure 1}), in which the main-reflector vertex and symmetry axis provide the principal reference for describing the antenna geometry. It also provides a suitable coordinate system for the ray tracing analysis performed in Ansys Zemax Studio and for future CAD-based electromagnetic modeling environments, such as Ansys or GRASP.  

The MR point cloud was fitted to a rotational paraboloid (Eq.\ref{paraboloid}) using nonlinear least squares. The fitted paraboloid vertex was defined as the origin of the MR-centred coordinate system, $(0,0,0)$, and its symmetry axis was aligned with the $z$-axis. Let a measured point in the original LS coordinate system be represented by:

\begin{equation}
\mathbf{p}_i = [x_i,\,y_i,\,z_i]^T.
\end{equation}

The transformation from the LS coordinate system to the MR-centred model system was written as:

\begin{equation}
\mathbf{p}_i^{\prime} =
\mathbf{R}
\left(
\mathbf{p}_i - \mathbf{t}
\right),
\end{equation}

\noindent where $\mathbf{t} = [t_x, t_y, t_z]^{T}$ is the translation vector and $\mathbf{R}$ is the rotation matrix. The rotation matrix was constructed from three Euler angles, $\theta_x$, $\theta_y$, and $\theta_z$, according to:

\begin{equation}
\mathbf{R}
=
\mathbf{R}_z(\theta_z)
\mathbf{R}_y(\theta_y)
\mathbf{R}_x(\theta_x),
\end{equation}

\noindent where $\mathbf{R}_x$, $\mathbf{R}_y$, and $\mathbf{R}_z$ denote the
standard right-handed rotation matrices about the $x$-, $y$-, and
$z$-axes, respectively.

In the transformed coordinate system, the rotational paraboloid was represented by:

\begin{equation}
z_{\mathrm{model}} =
\frac{x^2 + y^2}{4f},
\label{paraboloid}
\end{equation}

\noindent where $f$ is the fitted focal length. The parameter vector $
\boldsymbol{\beta} =
\left[
\theta_x,
\theta_y,
\theta_z,
t_x,
t_y,
t_z,
f
\right]
$ was estimated in \texttt{R} \citep{Rcite}  by minimising the sum of squared residuals,

\begin{equation}
J(\boldsymbol{\beta}) =
\sum_{i=1}^{N}
\left[
z_i^{\prime}
-
\frac{
\left(x_i^{\prime}\right)^2 +
\left(y_i^{\prime}\right)^2
}
{4f}
\right]^2.
\end{equation}

The fitted transformation parameters were then used to transform the MR point cloud into the MR-centred coordinate system.

The same rotation and translation parameters were applied to the SR and the four BWG mirror point clouds. Thus, all measured surfaces were expressed in a common coordinate system with the MR vertex at the origin, and $z$ as the optical axis.

Following this alignment, the registered point-clouds were rotated by $4.07$ radians about the MR symmetry (optical) axis so that BWG1 appeared edge-on in the selected $x-z$ projection, similar to the NEC schematic in Fig. \ref{Figure 2}. This rotation defined a convenient BWG reference frame for visualising and comparing the orientations of the remaining BWG mirrors. 

\subsubsection{Surface Fitting: Main and Subreflectors}
\label{sec:mr_sr_surface_fitting}

\begin{figure}[htpb]
	\centering
	\includegraphics[width=0.48\textwidth]{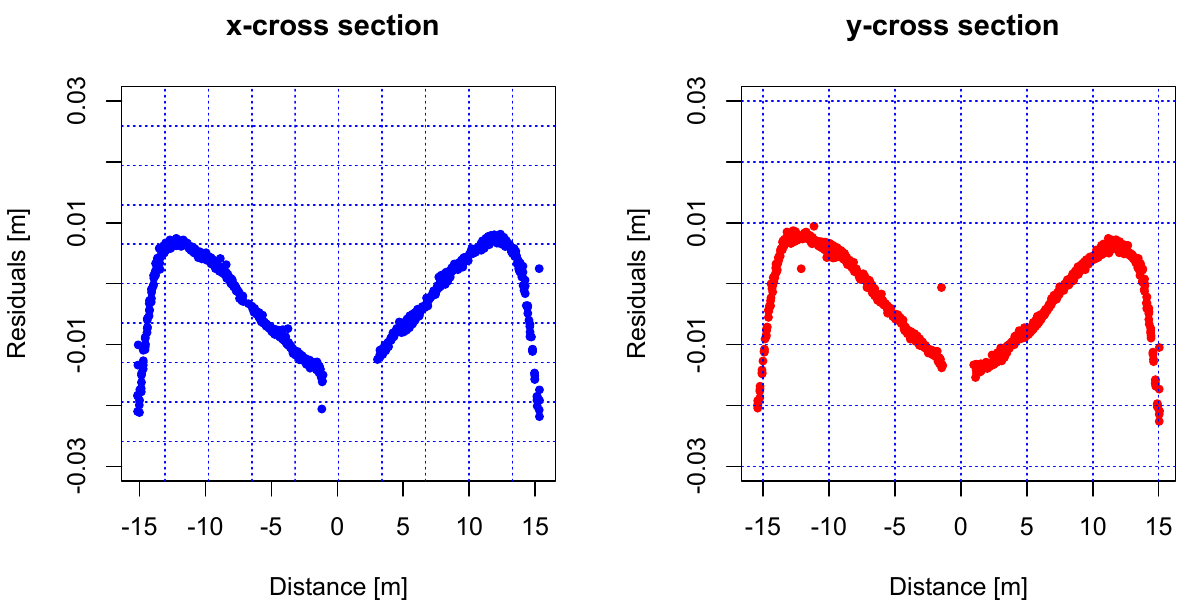}
	\caption{Post-fit residual profiles for the MR obtained using a paraboloidal least-squares fit. The left panel shows the residuals along the x-axis (elevation axis), while the right panel shows the residuals along the y-axis. The standard deviation of the residuals is approximately 7 mm. The systematic structure visible in both profiles indicates that a simple paraboloid does not provide an adequate representation of the reflector surface.} 
	\label{Figure 4}
\end{figure}

Dual-reflector antennas, such as the Warkworth 30-m Cassegrain system, use shaped MR and SR surfaces, with the MR being relatively shallower near the edge to maximize the antenna gain-to-noise temperature ratio ($G/T$) \citep{galindo1964design}. Consequently, fitting a rotational paraboloid to the measured MR point cloud resulted in an RMS surface residual of approximately $7.1\text{ mm}$. As shown in Fig.~\ref{Figure 4}, these residuals exhibited a systematic spatial structure, confirming that a rotational paraboloid does not represent the shaped reflector profile. Because proprietary manufacturing profiles were unavailable from NEC Corporation, a data-derived shaped profile was generated for the subsequent surface-error analysis. This reconstruction assumes that the designed MR is axisymmetric about its optical axis, while allowing its radial profile to depart from a classical paraboloid. The resulting profile represents a best-fit, scan-derived estimate of the intended axisymmetric surface. Hence, the reported RMS residual quantifies manufacturing and operational deviations from this fitted profile rather than the surface deviation from the proprietary original design.

The registered MR point cloud was rotated about its fitted symmetry axis in $10^{\circ}$ increments. At each angular position, a radial slice was extracted in the selected axial plane. The resulting slices were combined to form a representative radial surface profile. A spline function was then fitted to the combined radial data, providing a continuous relationship between radial distance and surface depth,

\begin{equation}
z_{\mathrm{ref}} = S(r),
\qquad
r = \sqrt{x^2+y^2},
\end{equation}
where $S(r)$ is the fitted spline profile.

The spline profile was rotated about the $z$ axis for all $x$ and $y$ in the data to generate a three-dimensional reference surface. For each measured point, the radial coordinate was calculated and the corresponding reference height was obtained from the spline. The surface residual was then calculated as the difference between the measured and reference heights,

\begin{equation}
\Delta z_i =
z_{i,\mathrm{measured}} -
S\left(\sqrt{x_i^2+y_i^2}\right).
\end{equation}

\begin{figure}[htpb]
	\centering
	\includegraphics[width=0.48\textwidth]{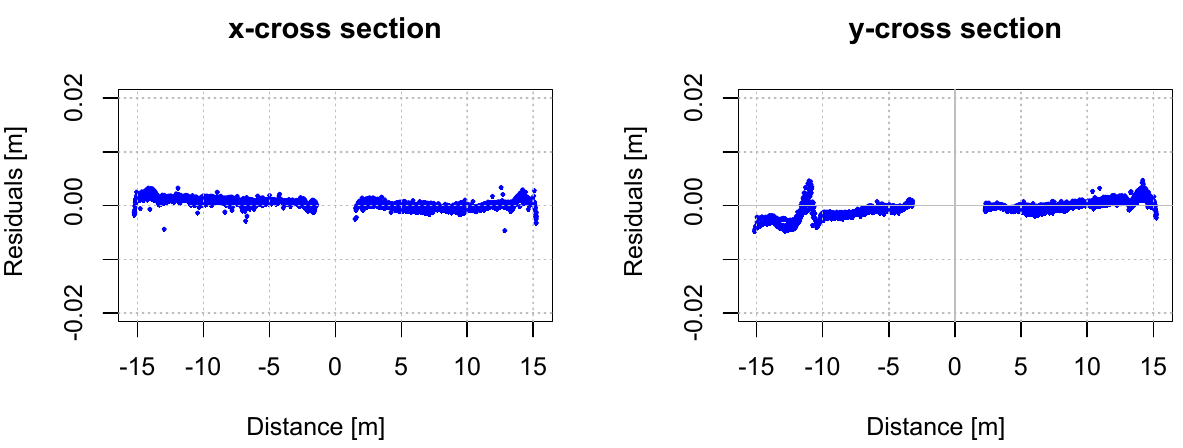}
	\caption{Post-fit residual profiles for the MR obtained using the theoretical reflector model. The left panel shows the residuals along the x-axis (elevation axis), and the right panel shows the residuals along the y-axis. The residual standard deviation is approximately 1 mm, representing a substantial improvement over the paraboloidal fit shown in Fig. 4 and demonstrating that the theoretical model accurately describes the reflector surface.} 
	\label{Figure 5}
\end{figure}

Because the residual $\Delta z_i$ is measured parallel to the $z$-axis, it was converted to an approximate orthogonal surface residual. The RMS of the residuals were then calculated by taking the standard deviation ($\sigma$) of the orthogonal surface residuals and was estimated to be 1.4 mm. The $x$ and $y$ cross-section of the residuals are presented in Figure \ref{Figure 5}. Since the underlying distribution of the residuals have a theoretical mean of 0 mm, RMS and $\sigma$ are identical.  
 
The surface RMS of the SR was estimated by adapting the methodology used in the 2019 analysis \cite{rasha2019conversion}. To ensure that any operational mounting tilts or lateral offsets of the SR relative to the MR optical ($z$) axis do not distort the intrinsic surface profile, the SR point cloud was first aligned locally using principal component analysis (PCA). The point cloud was centered at its vertex and fitted to a general hyperboloid model:
\begin{equation}
z_{\text{SR}} = c_s \sqrt{ \left(\frac{x - p}{a_s}\right)^2 + \left(\frac{y - q}{b_s}\right)^2 + 1 } + r,
\label{eq:sr_hyperboloid}
\end{equation}
where $a_s, b_s, c_s$ denote the hyperbolic shape parameters, and $p, q, r$ represent vertex translation offsets. Because the SR is also a shaped reflector, this initial hyperboloid fit resulted in a higher RMS residual of $5.6\text{ mm}$. Consequently, similar to the MR, radial slices were extracted and combined to derive an interpolated SR reference profile using the same spline-based procedure. The resulting profile was revolved about the SR symmetry axis to generate nominal surface heights ($z$) at the measured ($x$, $y$) coordinates, from which the RMS of the surface error was estimated as $1.5\text{ mm}$ (Table~\ref{Table 1}).

\subsubsection{Surface Fitting: Flat BWG Mirrors}
\label{sec:bwg_flat_fitting}

The flat beam-waveguide mirrors, BWG1 and BWG4, were modelled using orthogonal least-squares plane fitting. An implicit plane representation was used because the mirrors are tilted with respect to the global coordinate axes. Each point cloud was centred at its centroid, and singular-value decomposition (SVD) was applied to the centred coordinate matrix. The right singular vector associated with the smallest singular value was used as the normal to the fitted plane. Unlike a height-based model of the form $z=ax+by+c$, which minimises residuals only in the $z$-direction, the SVD approach treats all coordinate directions symmetrically and minimises the orthogonal distances from the measured points to the fitted plane. The surface RMS of BWG1 and BWG4 was estimated to be 0.7 and 1 mm respectively, and is presented in Table 1. 

\subsubsection{Surface Fitting: Curved BWG Mirrors}
\label{sec:bwg_curved_fitting}

To evaluate the surface quality of the curved beam-waveguide mirrors (BWG2 and BWG3), a surface fitting method using PCA and non-linear least squares was implemented, adapting the methodology used in the 2019 analysis \citep{rasha2019conversion}. Unlike the rotationally symmetric MR and SR, BWG2 and BWG3 are off-axis paraboloidal surfaces. Consequently, direct fitting of a global reference surface to the measured point clouds is sensitive to the initial parameter estimates and suffered from poor convergence. 

To improve the robustness of the fitting process, PCA was first applied to transform each segmented point cloud into a local coordinate system \((x',y',z')\), where the local \(z'\)-axis is aligned with the principal direction of minimum variance, corresponding approximately to the mean surface normal of the scanned patch. An off-axis paraboloid was then fitted to the transformed coordinates using non-linear least squares:

\begin{equation}
z'_{\text{model}} = a(x' - c)^2 + b(y' - d)^2 + e
\label{eq:curved_paraboloid_fit}
\end{equation}
where $a$ and $b$ denote the shape parameters, while $c$, $d$, and $e$ represent the local translation offsets of the coordinate vertex. 

The RMS of the surface residuals were estimated from the fitting, and is presented in Table 1.

\subsubsection{Angle Estimation}
\label{sec:mirror_orientation}

The physical position of each mirror was defined by the geometric centroid of its segmented point cloud (Table~\ref{Table 1}). To determine surface orientations and local coordinate frames, PCA was performed on the mean-centered point clouds. 

Singular Value Decomposition (SVD) of the sample covariance matrix yielded three mutually orthogonal unit eigenvectors $[\mathbf{v}_1, \mathbf{v}_2, \mathbf{v}_3]$. The first two eigenvectors ($\mathbf{v}_1, \mathbf{v}_2$) define the orthogonal principal axes spanning the mirror aperture plane, while the third eigenvector ($\mathbf{v}_3$) represents the local surface normal vector $\mathbf{n}$.

In the antenna coordinate system, the symmetry axis of the MR (the system optical axis) is aligned with the unit vector $\mathbf{k} = [0, 0, 1]^T$. The acute inclination tilt angle $\theta_{\text{acute}}$ of each mirror face relative to the optical $Z$-axis was evaluated via the vector dot product:

\begin{equation}
\theta_{\text{acute}} = \arccos\left( \frac{|\mathbf{n} \cdot \mathbf{k}|}{\|\mathbf{n}\| \|\mathbf{k}\|} \right) \times \frac{180^\circ}{\pi}
\label{eq:tilt_acute}
\end{equation}

The tilt angle of each BWG mirror with respect to the optical axis ($z$) is presented in Table \ref{Table 1}.

\subsubsection{Ray Tracing and Focal Point Estimation}
\label{sec:ray_tracing_focal_length}

The measured mirror positions and orientations were used to reconstruct
the Cassegrain optical system in Ansys Zemax OpticStudio. For ray-tracing purposes, the MR and SR were represented by ideal conic surfaces rather than by the measured shaped point-cloud profiles. The MR was modelled as a best-fit paraboloid and the SR as a best-fit hyperboloid, using their fitted radius-of-curvature, conic, and maximum-aperture parameters. The BWG curved mirrors were represented using their fitted off axis cut paraboloid surface parameters, while BWG1 and BWG4 were represented as plane surfaces.

The measured centroid coordinates defined the positions of the mirror vertices in the Zemax model. Collimated rays representing radiation from a distant source were incident on the MR and propagated through the SR and BWG optical chain towards the feed-horn region in the pedestal room. The resulting ray path was used to assess the consistency of the measured mirror positions and orientations with the expected Cassegrain optical configuration.

The effective focal position of each curved mirror was determined using the Zemax orthogonal descent optimisation function \citep{sahin2019open}. The image or detector-plane position was optimized to minimise the RMS spot size of the reflected rays. The resulting location was defined as the best-focus position. This definition does not require the rays to converge to an exact point; for example, the secondary best-focus region appeared as an elongated short line rather than a point, indicating aberration.

The effective focal point was calculated from the distance between the reference vertex of the relevant curved mirror and the minimum-RMS-spot-size plane. This procedure was applied independently to BWG2 and BWG3. The flat mirrors BWG1 and BWG4 didn't have a focus because plane surfaces have zero optical power.

\section{Results and Discussion}

Table~\ref{Table 1} presents the measured values obtained from this
analysis. The MR was measured to have an aperture diameter of
$30.465$~m and a focal length of $10.378$~m, with a best-fit surface
root-mean-square (RMS) residual of $1.4$~mm. Compared with the diameter
of $30.480$~m reported in the NEC schematic (Fig.~\ref{Figure 1}),
the percentage difference,
\[
\left(\frac{\text{schematic value}-\text{measured value}}
{\text{schematic value}}\right)\times100\%,
\]
is only $0.05\%$. This difference is negligible and well within the
expected measurement uncertainty of the LS.

The hyperbolic subreflector (SR) had a measured diameter of $2.717$~m and a surface RMS residual of $1.5$~mm. The corresponding NEC schematic value of $2.715$~m yields a percentage difference of $0.07\%$.

For the planar BWG mirrors, orthogonal-distance plane fitting yielded RMS residuals of $0.7$~mm for BWG1 and $1$~mm for BWG4. Their physical dimensions are also reported in Table~\ref{Table 1}. Unlike the MR and SR, the NEC schematic does not provide dimensional information for these mirrors.

Similarly, for the off-axis parabolic BWG mirrors, fitting an off-axis paraboloid to BWG2 and BWG3 yielded surface RMS residuals of $0.7$~mm and
$1.1$~mm, respectively. Their fitted dimensions are also reported in
Table~\ref{Table 1}.

In addition to the MR and SR diameters, the NEC schematic provides the
separation distance between the BWG mirrors and the relative offset
between the upper pair (BWG1, BWG2) and lower pair (BWG3, BWG4), which
together produce the slanted beam-waveguide geometry. In the schematic,
the distance between the upper and lower mirror pairs is given as
$2.3$~m. Although the schematic does not explicitly state that this value
represents the distance between mirror centres, this interpretation is
consistent with the accompanying drawing.

The Cartesian distance calculated between the BWG1 and BWG2 centroids
(Table~\ref{Table 1}) was $2.144$~m, a difference of $0.157$~m from
the schematic value. The corresponding distance between the BWG3 and
BWG4 centroids was $2.237$~m, a difference of $0.063$~m. The latter is
notably closer to the nominal schematic value than the former.

This discrepancy is consistent with the measured relative orientation of
the top BWG mirrors. From the surface-fitting and ray-tracing analysis,
BWG2 was found to require an azimuthal rotation of $-8.85^\circ$ about
the local $x$-axis relative to BWG1, whereas no equivalent rotation was
required between BWG3 and BWG4. Although the schematic
represents the BWG1--BWG2 and BWG3--BWG4 separations as nominally equal,
the measured configuration shows that these separations differ in
practice.

Considering only the horizontal displacement ( in $x$-) from the optical
($z$-)axis, Table~\ref{Table 1} shows that BWG2 and BWG3 have
$x$-displacements of $2.294$~m and $2.305$~m, respectively--a difference
of only $\pm5$~mm. This suggests that the nominal $2.3$~m schematic
distance corresponds more closely to the $x$-axis displacement from the
optical axis, consistent with BWG1 and BWG4 being positioned on the
$z$-axis in the schematic. Despite this discrepancy in the assumed
reference distance, the reconstructed geometry produced satisfactory
ray-tracing performance.

Between the upper curved mirror (BWG2) and the lower curved mirror
(BWG3), the registered point-cloud centroids define a three-dimensional
Euclidean separation of $D_{\mathrm{3D}} = 9.612$~m, corresponding to a
vertical drop of $\Delta Z = 9.519$~m and a horizontal separation of
$R_{xy} = 2.426$~m in the rotation-invariant $X$--$Y$ plane
(Table~\ref{Table 1}).

The physical slant angle subtended between the two curved mirrors was
then derived from the right-triangle relationship between the horizontal
and total separations,

\begin{equation}
\theta_{\mathrm{slant}} =
\arcsin\left(\frac{R_{xy}}{D_{\mathrm{3D}}}\right) =
14.62^\circ.
\label{eq:slant_angle_calc}
\end{equation}

Compared with the nominal schematic values
($R_{xy}=2.500$~m, $D_{\mathrm{3D}}=9.823$~m,
$\theta_{\mathrm{slant}}=14.74^\circ$), the measured geometry shows a
horizontal displacement deviation of only $7.4$~cm and a slant-angle
deviation of $0.12^\circ$.

\begin{table*}[t]
\centering
\small
\caption{Geometric dimensions, surface RMS residuals, centroid coordinates relative to the MR vertex $(0,0,0)$, and surface-normal tilt angles relative to the optical ($Z$) axis for the 30-m Cassegrain and BWG reflectors.}
\resizebox{\textwidth}{!}{%
\begin{tabular}{l c c c c c c}
\toprule
\textbf{Parameters} & \textbf{Main Reflector} & \textbf{Subreflector} & \textbf{BWG1} & \textbf{BWG2} & \textbf{BWG3} & \textbf{BWG4} \\
 & & & \textbf{(Flat)} & \textbf{(Curved)} & \textbf{(Curved)} & \textbf{(Flat)} \\
\midrule
\textbf{Diameter [m]} & 30.465 & 2.717 & $x=2.6310$ & $x=3.0033$ & $x=2.9463$ & $x=2.5963$ \\
 & & & $y=1.8270$ & $y=2.1325$ & $y=2.1342$ & $y=1.8281$ \\
\textbf{Depth [m]} & 5.596 & 0.690 & 0.0109 & 0.0620 & 0.0573 & 0.04057 \\
\textbf{Surface RMS [m]} & 0.0014 & 0.0015 & 0.0007 & 0.0007 & 0.0011 & 0.001 \\
\textbf{Ray-traced focal point [m]} & (0,0,10.378) & MR+SR (0,0,0.847) & infinite & (-4.847,0,-3.029) & (-4.847, -2.5, -12.80) & infinite \\
\midrule
\multicolumn{7}{c}{\textbf{Position of Mirror Centroids from Main Reflector Vertex $(0,0,0)$ [m]}} \\
\midrule
$\Delta X$ [m] & ------ & 0.017 & 0.151 & 2.294 & 2.305 & 0.155 \\
$\Delta Y$ [m] & ------ & 0.008 & -0.0167 & -0.034 & -1.469 & -1.512 \\
$\Delta Z$ [m] & ------ & 9.867 & -3.028 & -2.981 & -12.500 & -12.460 \\
\textbf{Normal--$Z$ Angle [$^\circ$]} & ------ & ------ & 45.10 & 45.10 & 133.90 (46.10) & 134.69 (45.31) \\
\bottomrule
\end{tabular}
\label{Table 1}
}
\end{table*}

\begin{figure}[htpb]
	\centering
	\includegraphics[width=0.48\textwidth]{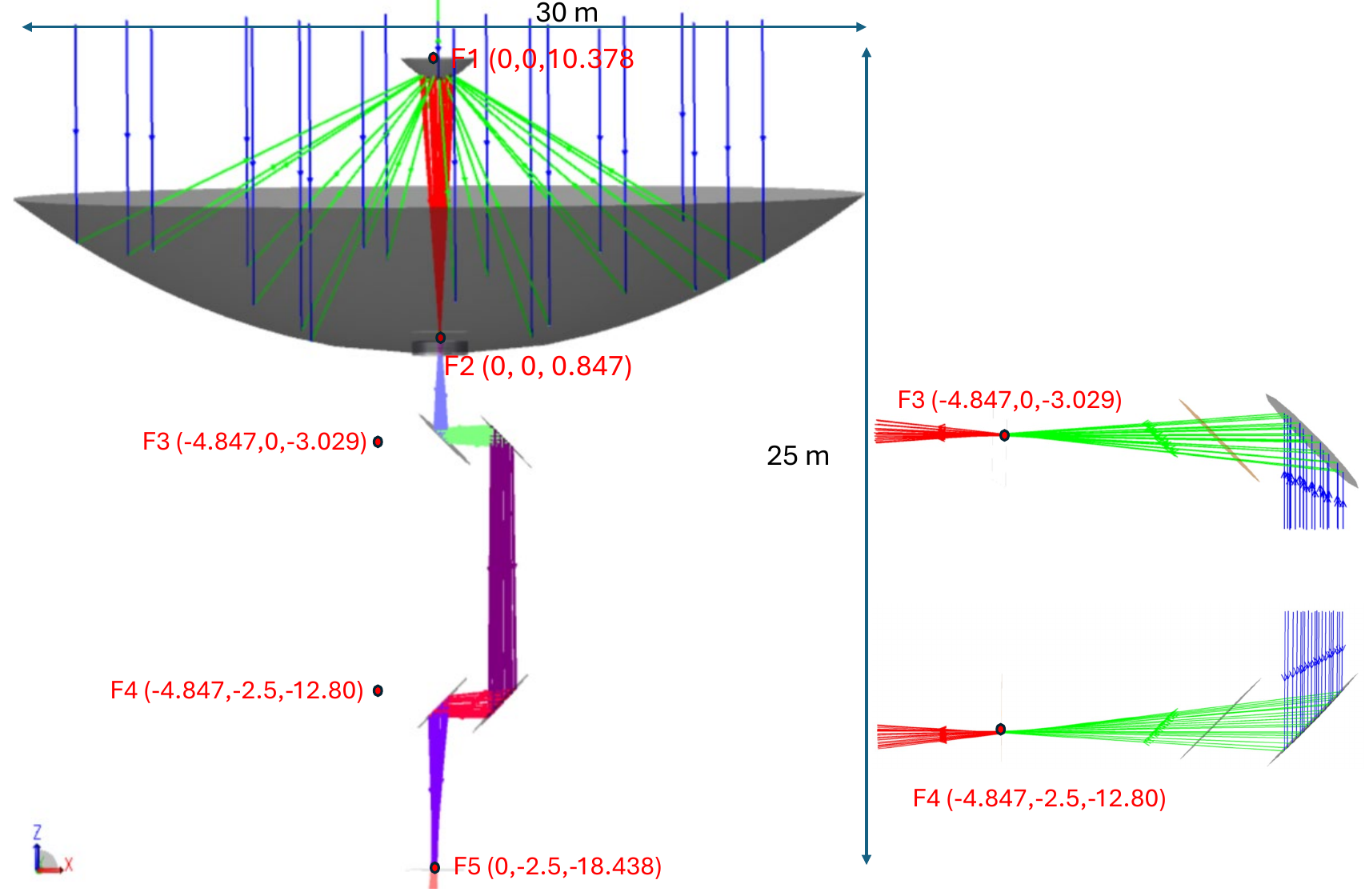}
\caption{Three-dimensional ray-tracing reconstruction of the antenna optical system based on the surface geometry parameters listed in Table~\ref{Table 1}. Key ray-traced focal points are indicated: the main reflector prime focus ($F_1$), the secondary Cassegrain focus ($F_2$), the focal points of the curved mirrors BWG2 ($F_3$) and BWG3 ($F_4$), and the final system focal point ($F_5$) at the feed-horn aperture in the pedestal room. The fitted main reflector focal length ($10.378\text{ m}$) shows exact agreement with the ray-tracing convergence.}
	\label{Figure 6}
\end{figure}

\subsection{Antenna Efficiency Estimation}
\label{sec:efficiency}

The measured surface RMS values allow an estimate of the antenna's
aperture efficiency using the Ruze equation introduced in
Eq.~\eqref{eq:ruze}. The Warkworth 30-m antenna was originally designed
for C-band operation, at approximately 6 GHz. Table~\ref{tab:ruze_efficiency} presents the surface-efficiency term calculated at representative C-band frequencies
(4~GHz and 6~GHz), together with the S (2.3~GHz) and X-band value (8~GHz) for comparison with the frequency sensitivity discussed in Section~\ref{sect:intro}.

The MR RMS of 1.4~mm alone yields a surface-efficiency term of approximately 94.7\% at 4~GHz and 88.4\% at 6~GHz, indicating that the MR surface remains well within tolerance for the antenna's originally intended operating band. However, since the Cassegrain BWG system routes the received signal through the SR and all four BWG mirrors before reaching the feed horn, a main-reflector-only efficiency estimate does not represent the full optical path. 

For the multi-surface estimate, the RMS residuals of the reflecting surfaces were combined in quadrature. The MR and SR were treated as near-normal reflectors, while the BWG mirrors were weighted by their angle of incidence. The BWG residuals are measured normal to each fitted surface; therefore, only the component of this residual along the incident optical path contributes to the equivalent surface-error term. For a mirror at incidence angle \(\theta\),
measured from the surface normal, this gives an equivalent contribution \(\sigma_{\mathrm{BWG}}\cos\theta\). Since the BWG mirrors are approximately at \(45^\circ\), each BWG variance term was therefore multiplied by \(\cos^2 45^\circ = 0.5\) in the quadrature sum:

\begin{equation}
\sigma_{\rm sys} =
\sqrt{
\sigma_{\rm MR}^{2}+\sigma_{\rm SR}^{2}
+\cos^2(45^\circ)\sum_{j=1}^{4}\sigma_{{\rm BWG}j}^{2}
}
\label{eq:system_rms}
\end{equation}

Using the measured RMS values gives \(\sigma_{\rm sys}\approx2.3\) mm. This corresponds to surface-error efficiency terms of approximately 86.4\% at 4 GHz and 71.9\% at 6 GHz.

\begin{table}[htbp]
\centering
\caption{Ruze surface-efficiency estimates at S-band, C-band, and X-band,
using the main-reflector-only RMS (1.4~mm) and the angle-weighted
full-system RMS (2.3~mm).}
\label{tab:ruze_efficiency}
\begin{tabular}{lccc}
\hline
Frequency & Wavelength & $\eta_{\mathrm{MR\text{-}only}}$ & $\eta_{\mathrm{full\text{-}system}}$ \\
\hline
2.3~GHz (S-band) & 130.4~mm & 98.2\% & 95.3\% \\
4~GHz (C-band)   & 75.0~mm  & 94.7\% & 86.4\% \\
6~GHz (C-band)   & 50.0~mm  & 88.4\% & 71.9\% \\
8~GHz (X-band)   & 37.5~mm  & 80.3\% & 55.8\% \\
\hline
\end{tabular}
\end{table}

The difference between the main-reflector-only and
full-system estimates, even within the antenna's native C-band design range, demonstrates that the SR and BWG optics are not
negligible contributors to overall efficiency in a multi-surface
Cassegrain system. The efficiency decreases further at higher
frequencies: at X-band, the full-system efficiency term falls to
approximately 55.8\%. These results indicate that, while the antenna's surface quality remains suitable for C-band operation, higher-frequency operation would require further RF verification and may require surface correction or refurbishment. An alternative for high-frequency receivers would be to place them at the
Cassegrain focus, avoiding the additional surface-error contribution from the BWG mirrors.

It should be noted that the fitted surface models used to derive the
reported RMS values are idealised representations, rather than the true shaped profiles of each reflecting surface. In particular, the standard off-axis paraboloid fitted to the curved BWG mirrors (BWG2 and BWG3) is a simplified approximation; in principle, these mirrors may be shaped surfaces rather than true paraboloids, similar to the MR and SR. Where this is the case, part of the reported RMS residual reflects the mismatch between the fitted idealised model and the actual designed shape, rather than genuine surface deviation or degradation. This effect would tend to
inflate the RMS estimate for the affected surfaces, and consequently the resulting Ruze efficiency figures reported here should be regarded as a conservative (lower-bound) estimate of the antenna's true optical performance. The actual efficiency achieved by the antenna in its current condition may therefore be somewhat higher than indicated by these values.

\subsection{Measurement Uncertainty}
\label{sec:uncertainty}

The measurement uncertainty ($u_c$) in this study was evaluated using the error budget established in \cite{rasha2026error}. Three sources of instrumental error were considered: $(i)$ random measurement noise ($0.20\text{ mm}$), arising from range and angular variation in measurements; $(ii)$ two-face calibration stability ($0.45\text{ mm}$), representing the variation in measurement offset between the two faces (front and reverse) of the LS; and $(iii)$ tilt-induced bias ($0.42\text{ mm}$), resulting from tilting the LS from its standard upright position. Adding these three contributions in quadrature yielded a baseline standard uncertainty ($1\sigma$) of $u_c \approx 0.65\text{ mm}$.

The MR, SR, BWG3, and BWG4 were scanned with the LS in an upright orientation, while scanning BWG1 required lowering the LS in an inverted mounting configuration (Fig.~\ref{Figure 2}). The intermediate mirror, BWG2, was captured in both setups—from above in the inverted scan and from below in the upright scan—providing a common overlapping reference surface for registering the upper and lower scans. Inverted operation is a supported mounting mode for the LS, and manufacturer guidelines \cite{FARO_inverted_guidelines} were followed throughout the process, ensuring that no additional orientation-dependent bias was introduced.

Combining the scans using targets and common surfaces yielded a mean point error of $0.50\text{ mm}$ in FARO SCENE, defined as the average 3D residual between corresponding registration targets across scan setups. Substituting this registration uncertainty ($0.50\text{ mm}$) for the tilt-bias term yields a combined measurement uncertainty of $u_c \approx 0.70\text{ mm}$ ($1\sigma$).
For a representative frequency of $6\text{ GHz}$, the angle-weighted
six-surface RMS error of $2.3\text{ mm}$ corresponds to an estimated
surface-error efficiency of $71.9\%$ (a gain loss of $28.1\%$;
Table~\ref{tab:ruze_efficiency}). Following the quadrature relationship of the surface errors ($\sigma_{\text{struct}}$) and measurement uncertainty ($u_c$), $\sigma_{\text{struct}} = \sqrt{\sigma_{\text{obs}}^2 - u_c^2}$ \citep{rasha2026error}, using $0.70\text{ mm}$ for $u_c$ yields a structural RMS of approximately $2.2\text{ mm}$. This shifts the predicted efficiency to approximately $73.6\%$ (a gain loss of $26.4\%$), a difference of about $1.7$ percentage points. The predicted performance therefore remains dominated by physical surface residuals rather than measurement uncertainty.

For derived parameters such as mirror centroids and surface normals, coordinates were fitted over large point samples ($N \approx 4{,}000\text{--}200{,}000$). Spatial averaging reduces centroid position uncertainties to the sub-millimeter level and closely agree with the values in the NEC schematic.

\section{Conclusion}
\label{sec:conclusion}

The conversion of the Warkworth 30-m telecommunications antenna into a radio telescope was reported by \citet{woodburn2015conversion}, who measured the MR surface at 6$^\circ$ elevation and found it adequate for conversion, while recommending a more detailed study. \citet{rasha2019conversion} then measured the MR and SR at ten elevations between 90$^\circ$ and 6$^\circ$ and found no
visible elevation-dependent deformation. This study extends that work to the beam-waveguide (BWG) mirrors.

Using terrestrial laser scanning (LS), we characterised the surfaces, geometry and optics of the complete reflecting system of the Warkworth antenna, for a system with incomplete original design documentation. The main reflector (MR), sub-reflector (SR) and four BWG mirrors were scanned at the 90$^\circ$ elevation, registered in a common frame, segmented and fitted to their respective reflector models, yielding surface RMS errors from 0.7~mm for the flat BWG1 mirror to 1.5~mm for the SR. Measured reflector diameters and mirror separations agree with the manufacturer schematic to within a few per cent, indicating
that the overall geometry remains close to its original configuration despite decades of service. Ray tracing of the measured geometry reproduces the expected Cassegrain optical path. This is a consistency check on the point-cloud-derived geometry, and it gives the focal lengths of the curved mirrors and the geometric focus at the feed position.

Using the measured surface RMS values, the surface-error efficiency was estimated with the Ruze equation for the MR alone and for the six-surface optical train combined in quadrature (Sec.~\ref{sec:efficiency}). At 6~GHz, the original C-band operating frequency, the MR surface RMS corresponds to an indicative surface-error efficiency of about 88\%, which falls to about 71.9\% when the SR and BWG mirrors are included. These are model-based estimates rather than measured efficiencies. They
indicate that surface-quality assessment of a converted multi-surface Cassegrain antenna should not rely on the MR alone, and that the SR and curved BWG mirrors can contribute to the error budget.

The measurements provide the surface RMS and indicative surface-error efficiency, together with the mirror positions, orientations, focal lengths and CAD-compatible reconstructed surfaces. These can support receiver placement, future band upgrades, including for deep-space tracking, and physical-optics and structural analysis. The focus at the feed position is also relevant to the geometric delay models used in geodetic VLBI, although this study does not evaluate those models. To the authors' knowledge, this is the first LS study to measure the MR, SR and BWG mirrors of a Cassegrain antenna in a single frame, and to trace the reconstructed optical system through to the feed position.

\section*{Data Availability}

This project was supported by Space Operations New Zealand, and the laser scanning datasets and code generat
relevant data and processing scripts can be made available from the corresponding author upon request, subject to approval by Space Operations New Zealand.

\end{document}